\documentclass[11pt,a4paper]{article}
\usepackage[T1]{fontenc}
\usepackage{lmodern}
\usepackage[margin=25mm]{geometry}
\usepackage{amsmath,amssymb,amsthm,mathtools}
\usepackage{microtype,needspace}
\usepackage[hidelinks]{hyperref}
\hypersetup{
  pdftitle={Constant-Factor Hardness for Densest k-Subgraph from a Weighted Cut Gap},
  pdfauthor={Shaked Rashkovits},
  pdfsubject={Research note: a reduction from the Weighted Cut Gap problem}
}
\newtheorem{theorem}{Theorem}
\newtheorem{lemma}{Lemma}
\newtheorem{corollary}{Corollary}
\theoremstyle{definition}
\newtheorem{problem}{Problem}
\newcommand{\cut}{\operatorname{cut}}
\newcommand{\OPT}{\operatorname{OPT}}
\newcommand{\E}{\mathbb E}

\title{Constant-Factor Hardness for Densest $k$-Subgraph\\from a Weighted Cut Gap}
\author{Shaked Rashkovits}
\date{First posted on Zenodo on October 11, 2026\\[2pt]Revised December 5, 2026\\[4pt]{\small \href{https://doi.org/10.5281/zenodo.23295937}{Version 1.0 (doi:10.5281/zenodo.23295937)}\quad \href{https://doi.org/10.5281/zenodo.23301722}{Version 1.2 (doi:10.5281/zenodo.23301722)}}}

\begin{document}
\maketitle

\begin{abstract}
We give a deterministic polynomial-time reduction from the Weighted Cut Gap promise problem to approximating Densest $k$-Subgraph within a factor $1-\delta$, for some constant $\delta>0$. The reduction produces simple unweighted bipartite graphs of maximum degree $13$, with $k$ equal to half the number of vertices. We also give a reduction to approximating Densest At-Least-$k$-Subgraph on bipartite graphs of maximum degree $52$.
If the Weighted Cut Gap problem is NP-hard, then both problems are NP-hard to approximate within a constant factor. We show that the NP-hardness of the Weighted Cut Gap problem follows from intermediate results in OpenAI's 2026 work on Uniform Sparsest Cut, assuming the cited statements are correct.
\end{abstract}

\section{Introduction}

Given a simple undirected graph $G=(V,E)$ and an integer $1\le k\le |V|$, the Densest $k$-Subgraph problem asks us to find a subset $S\subseteq V$ of exactly $k$ vertices that maximizes the number of edges induced by $S$. On the algorithmic side, Bhaskara et al.~\cite{BCCFV} give a polynomial-time $O(n^{1/4+\varepsilon})$-approximation for every fixed $\varepsilon>0$, where $n$ is the number of vertices.

Despite extensive work on the problem, neither a polynomial-time constant-factor approximation algorithm nor NP-hardness of approximation within any fixed constant factor was known as of May 2026~\cite{LMT26}.

Previous hardness results rely on stronger complexity assumptions. Feige~\cite{Feige} proves constant-factor inapproximability assuming average-case hardness of refuting random 3SAT instances, while Khot~\cite{Khot} rules out a polynomial-time approximation scheme under a randomized subexponential-time hardness assumption for NP. Under the Exponential Time Hypothesis, Manurangsi~\cite{Manurangsi} rules out even approximation factors that grow with $n$. None of these results establishes constant-factor NP-hardness.

In this paper, we give a polynomial-time reduction from the Weighted Cut Gap promise problem to approximating Densest $k$-Subgraph. We show that, for some constant $\delta>0$, a polynomial-time $(1-\delta)$-approximation for Densest $k$-Subgraph would yield a polynomial-time algorithm for the Weighted Cut Gap problem. Thus, if the Weighted Cut Gap problem is NP-hard, so is approximating Densest $k$-Subgraph within this factor.

We also show that the hardness persists when the graph is bipartite and every vertex has degree $12$ or $13$, with $k$ exactly half the number of vertices. To obtain this result, we replace the cliques in our construction by regular bipartite graphs and show that a solution can still be rounded to whole groups of vertices.

We then use these graphs to prove constant-factor hardness for Densest At-Least-$k$-Subgraph, where the goal is to choose at least $k$ vertices and maximize the number of induced edges per vertex. By adding a disjoint regular graph, we can transform any feasible solution into one that selects exactly $k$ vertices from the original graph. The resulting hardness holds on bipartite graphs of maximum degree $52$.

Throughout the paper, the hardness conclusions are conditional on the NP-hardness of the Weighted Cut Gap problem. Only the derivation of this premise in Section~\ref{sec:source} uses intermediate results from OpenAI's 2026 preprint on Uniform Sparsest Cut~\cite{OpenAI}.

Following the first public release of this paper in October 2026, Czupor~\cite{Czupor} obtained constant-factor NP-hardness of approximation for Densest $k$-Subgraph via a different reduction. While his result concerns general graphs, our reduction establishes the same type of hardness, conditional on the NP-hardness of the Weighted Cut Gap problem, even for bipartite graphs in which every vertex has degree $12$ or $13$ and $k$ is exactly half the number of vertices. We also extend the reduction to Densest At-Least-$k$-Subgraph.

Bonnet~\cite[Lemma~3]{Bonnet} derives a related cut gap with uniform vertex weights from OpenAI's construction and uses it to prove hardness of approximation for treewidth and other graph parameters.

\section{Definitions and background}

For any graph $J$ let $e_J(S)$ denote the total weight of edges with both endpoints in $S$, and let $\cut_J(S)$ denote the total weight of edges with exactly one endpoint in $S$. In an unweighted graph, every edge is understood to have weight $1$, so $e_J(S)$ is simply the number of edges induced by $S$.
For an unweighted graph $H$, define
\[
\OPT_k(H)=\max_{\substack{S\subseteq V(H)\\|S|=k}}e_H(S).
\]
We use the maximization convention: a $(1-\delta)$-approximation returns a set of exactly $k$ vertices inducing at least $(1-\delta)\OPT_k(H)$ edges.

\subsection{The Weighted Cut Gap problem}

Fix a rational constant $L>0$. The input consists of $m\ge2$ vertices with rational weights $\mu_i\ge0$ satisfying $\sum_i\mu_i=1$, and nonnegative rational edge weights $c_{ij}=c_{ji}$. The input weights have polynomial binary encoding length and satisfy $\sum_{i<j}c_{ij}\le L$.
For a vertex set $U$, write $\mu(U)=\sum_{i\in U}\mu_i$. 
Weighted Sparsest Cut seeks to minimize $\frac{\cut_c(U)}{\mu(U)(1-\mu(U))}$ over sets with $0<\mu(U)<1$.

Fix $\tau=1/20000$.

\Needspace{12\baselineskip}
\begin{problem}[Weighted Cut Gap]\label{prob:cut-gap}
The task is to distinguish
\begin{align}
\text{YES:}\quad &\text{some }U\text{ satisfies }\tau\le\mu(U)\le1-\tau\text{ and }\cut_c(U)\le1;\notag\\
\text{NO:}\quad &\frac{\cut_c(U)}{\mu(U)(1-\mu(U))}\ge\frac{64}{\tau}
\quad\text{for every }U\text{ with }0<\mu(U)<1.\label{eq:starting-gap}
\end{align}
\end{problem}

\begin{theorem}\label{thm:main}
Let $\delta=\tau/(192(L+4))$. A deterministic polynomial-time $(1-\delta)$-approximation for Densest $k$-Subgraph on simple unweighted graphs yields a deterministic polynomial-time algorithm for Problem~\ref{prob:cut-gap}.
\end{theorem}

\section{Proof of the main result}

\begin{proof}[Proof of Theorem~\ref{thm:main}]
We first construct a regular weighted graph $F$ preserving a cut gap, and then replace its vertices by cliques to obtain a simple unweighted graph $H$. A sufficiently accurate Densest $k$-Subgraph algorithm, called for every relevant target size, distinguishes the two cases of Problem~\ref{prob:cut-gap}.

\subsection{Constructing a regular weighted graph with a cut gap}

We construct a regular weighted graph $F$ by replacing each original vertex $i$ with a set $V_i$ of $n_i$ copies. The number of copies should approximate the original vertex weight $\mu_i$, while also allowing us to make $F$ regular.

Let $d_i=\sum_{j\ne i}c_{ij}$ be the weighted degree of vertex $i$ in the original graph. We choose
\begin{equation}\label{eq:scales}
D=\frac{16(L+4)}{\tau},\qquad K=\left\lceil\frac{16m}{\tau}\right\rceil,\qquad r=\frac{D}{K},
\end{equation}
and replace each vertex $i$ by
\begin{equation}\label{eq:counts}
n_i=\max\left\{2,\left\lceil K\left(\mu_i+\frac{d_i}{D}\right)\right\rceil\right\}
\end{equation}
copies. Let $N=\sum_i n_i$ denote the total number of vertices in $F$.

For distinct $i,j$, place an edge of weight $c_{ij}/(n_i n_j)$ between every vertex of $V_i$ and every vertex of $V_j$. The total weight between the two sets is exactly $c_{ij}$. Thus, any cut consisting of whole sets of copies has exactly the same cost as the corresponding cut in the original graph.

We now choose the weights of edges within each $V_i$ to make $F$ regular. 
Any copy of vertex $i$ has weighted degree $d_i/n_i$ from edges connecting it to other sets of copies. If every edge within $V_i$ has weight $x_i$, its total weighted degree is
\[
\frac{d_i}{n_i}+(n_i-1)x_i.
\]
Requiring this degree to equal $r$ gives
\begin{equation}\label{eq:within}
x_i=\frac{r-d_i/n_i}{n_i-1}.
\end{equation}
Since $n_i\ge K(\mu_i+d_i/D)$ and $r=D/K$, we have $rn_i-d_i\ge D\mu_i\ge0$. Thus all internal edge weights are nonnegative, and by construction every vertex of $F$ has weighted degree exactly $r$.

Since $\sum_i\mu_i=1$ and our choice of $n_i$ guarantees $n_i\ge K\mu_i$ for every $i$, we have
\[
N=\sum_i n_i\ge K\sum_i\mu_i=K.
\]
We now show that $N$ is also not much larger than $K$.
Summing over all $m$ original vertices using the definition of $n_i$, we obtain
\[
\begin{aligned}
N=\sum_i n_i
&\le \sum_i\left(K\mu_i+\frac{Kd_i}{D}+2\right)\\
&=K\sum_i\mu_i+\frac{K}{D}\sum_i d_i+2m\\
&=K+\frac{2K}{D}\sum_{i<j}c_{ij}+2m\\
&\le K+\frac{2KL}{D}+2m.
\end{aligned}
\]
Our choices of $D$ and $K$ ensure that
\[
\frac{2KL}{D}+2m\le\frac{\tau K}{4}.
\]
Therefore,
\[
K\le N\le K(1+\tau/4)<2K.
\]

We will distinguish the YES and NO cases by considering cuts whose smaller side contains between $\tau N/2$ and $N/2$ vertices. We first show that every YES instance gives such a cut of cost at most $1$, and then that every such cut in a NO instance costs at least $4$.

\textbf{YES case.}

Suppose the original instance is YES, and let $U$ be a set satisfying $\tau\le\mu(U)\le1-\tau$ and $\cut_c(U)\le1$.

Let $S$ consist of all copies of the vertices in $U$. Since the total weight between any two sets of copies equals the weight of the corresponding original edge, the cut cost is preserved:
\[
\cut_F(S)=\cut_c(U)\le1.
\]
We also need to show that both sides of this cut contain sufficiently many vertices. Recall that $n_i\ge K\mu_i$ for every original vertex $i$, and $N<2K$. Therefore,
\[
|S|=\sum_{i\in U}n_i\ge K\mu(U)\ge K\tau>\frac{N}{2}\tau,
\]
and similarly,
\[
N-|S|=\sum_{i\notin U}n_i\ge K(1-\mu(U))\ge K\tau>\frac{N}{2}\tau.
\]
So both sides contain at least $\tau N/2$ vertices. 
Taking the smaller side as $S$, we obtain
\begin{equation}\label{eq:yes-in-F}
\frac{\tau N}{2}\le|S|\le\frac N2,\qquad \cut_F(S)\le1.
\end{equation}

\textbf{NO case.}

Suppose the original instance is NO. Consider any cut in $F$ with at least $\tau N/2$ vertices on each side.

For each set of copies $V_i$, assign vertex $i$ the color (side of the cut) held by the majority of its copies, breaking ties arbitrarily. Let $U$ be the color class in the original graph with weight at most $1/2$, and let $S$ be the side of the chosen cut in $F$ with the same color as $U$.

Let
\[
f_i=\frac{|S\cap V_i|}{n_i}
\]
be the fraction of copies of vertex $i$ that belong to $S$. Thus $f_i\ge1/2$ for $i\in U$, and $f_i\le1/2$ for $i\notin U$.

Let $z$ be the total weight of the vertices in $S$, where each copy in $V_i$ is assigned weight $\mu_i/n_i$. Thus,
\[
z=\sum_i\mu_i f_i.
\]
We first use the size of $S$ to obtain a lower bound on $z$.  
Since $n_i\ge K\mu_i$, $N-K\le\tau K/4$, and $0\le f_i\le1$, we have
\[
\begin{aligned}
|S|=\sum_i n_i f_i
&=K\sum_i\mu_i f_i+\sum_i(n_i-K\mu_i)f_i\\
&\le Kz+\sum_i(n_i-K\mu_i)\\
&=Kz+(N-K)\\
&\le Kz+\frac{\tau K}{4}.
\end{aligned}
\]
Since $|S|\ge\tau N/2\ge\tau K/2$, we obtain
\[
z\ge\frac{\tau}{4}.
\]
We now bound from below the cost of the cut in $F$ using two types of edges.

First, consider the edges between different sets of copies. If an original edge $\{i,j\}$ crosses $U$, with $i\in U$ and $j\notin U$, then at least half of $V_i$ lies in $S$, and at least half of $V_j$ lies outside $S$. The fraction of crossing edges between these sets is
\[
f_i(1-f_j)+(1-f_i)f_j
=\frac12-2\left(f_i-\frac12\right)\left(f_j-\frac12\right)
\ge\frac12.
\]
These edges therefore contribute at least $c_{ij}/2$ to the cut cost in $F$.

Summing over all original edges crossing $U$, 
and using the NO condition $\cut_c(U)\ge(64/\tau)\mu(U)(1-\mu(U))$ when $\mu(U)>0$ (and nonnegativity when $\mu(U)=0$),
together with $\mu(U)\le1/2$, we obtain
\[
\frac12\cut_c(U)
\ge\frac{32}{\tau}\mu(U)(1-\mu(U))
\ge\frac{16}{\tau}\mu(U).
\]

Next, we count the edges crossing the cut inside the sets $V_i$ for which $i\notin U$.

For each such $i$, the majority of copies in $V_i$ lie outside $S$. Thus, $n_i f_i$ copies lie in $S$, and at least $n_i/2$ copies lie outside $S$. Since every two copies in $V_i$ are connected, there are at least
\[
(n_i f_i)\cdot\frac{n_i}{2}
\]
edges crossing the cut within $V_i$.

Recall that each of these edges has weight $x_i$, and our choice of $n_i$ guarantees
\[
x_i=\frac{rn_i-d_i}{n_i(n_i-1)}
\ge\frac{D\mu_i}{n_i^2}.
\]
Therefore, the total weight of these crossing edges within $V_i$ is at least
\[
(n_i f_i)\cdot\frac{n_i}{2}\cdot x_i
\ge\frac{D}{2}\mu_i f_i.
\]
Summing over all $i\notin U$, and using $D\ge64/\tau$, we conclude that these internal edges contribute at least
\[
\frac{D}{2}\sum_{i\notin U}\mu_i f_i
=\frac{8(L+4)}{\tau}\sum_{i\notin U}\mu_i f_i
\ge\frac{32}{\tau}\sum_{i\notin U}\mu_i f_i.
\]
Combining the two contributions and using $f_i\le1$, we obtain
\[
\begin{aligned}
\cut_F(S)
&\ge\frac{16}{\tau}\mu(U)
+\frac{32}{\tau}\sum_{i\notin U}\mu_i f_i\\
&\ge\frac{16}{\tau}
\left(\sum_{i\in U}\mu_i f_i
+\sum_{i\notin U}\mu_i f_i\right)\\
&=\frac{16}{\tau}z
\ge\frac{16}{\tau}\cdot\frac{\tau}{4}=4.
\end{aligned}
\]

Thus every cut in $F$ with at least $\tau N/2$ vertices on each side has cost at least $4$.

Since $F$ is $r$-regular, every vertex set $S$ satisfies
\begin{equation}\label{eq:regularity}
2e_F(S)+\cut_F(S)=r|S|.
\end{equation}
Thus, among sets of the same size, maximizing internal edge weight is equivalent to minimizing cut cost.

\subsection{Passing to a simple unweighted graph}

To obtain an instance of Densest $k$-Subgraph without edge weights, we now construct a simple graph $H$. For each vertex $u$ of $F$, introduce a clique $C_u$ of $t$ vertices, where the integer $t$ will be chosen below. Let $w_{uv}$ denote the weight of the edge $uv$ in $F$, with $w_{uv}=0$ for nonedges.
To represent $w_{uv}$ in the unweighted graph $H$, define
\begin{equation}\label{eq:matching-count}
 a_{uv}=\left\lfloor\frac{t w_{uv}}{2r}\right\rfloor
\end{equation}
and add $a_{uv}$ edge-disjoint perfect matchings between $C_u$ and $C_v$. Each matching has $t$ edges, so the total number of edges between these two cliques is $ta_{uv}$, approximately $t^2w_{uv}/(2r)$.

The factor $2r$ has a second purpose. Since $F$ is $r$-regular, each vertex in $C_u$ has at most
\[
 \sum_{v\ne u}a_{uv}\le\frac{t}{2r}\sum_{v\ne u}w_{uv}=\frac t2
\]
neighbors outside $C_u$. Also $a_{uv}\le t/2<t$, so all the matchings can be chosen with distinct edges. For the NO case, we must ensure that selecting parts of several cliques cannot produce a better solution than selecting whole cliques. The following lemma establishes this.

\begin{lemma}[Clique rounding]\label{lem:cliques}
Suppose a simple graph is partitioned into cliques of size $t$, and each vertex has at most $t/2$ neighbors outside its own clique. For any set of $kt$ vertices, taking the union of the $k$ cliques with the largest intersections with that set does not decrease the number of induced edges.
\end{lemma}
\begin{proof}
Let $S$ be a set of $kt$ vertices, and let $S'$ be the union of the $k$ most occupied cliques. Let $q$ be the number of vertices added to the retained cliques; the same number of selected vertices is removed from the other cliques. The claim is immediate when $q=0$. Otherwise, let $h$ be the smallest number of vertices of $S$ in any retained clique. 
Every discarded clique contains at most $h$ vertices of $S$.

Completing a retained clique containing $s\ge h$ vertices of $S$ requires adding $t-s$ vertices and gains
\[
\binom t2-\binom s2=\frac{(t-s)(t+s-1)}2\ge\frac{(t-s)(t+h-1)}2
\]
induced edges within that clique. Since the total number of added vertices is $q$, summing over all retained cliques gives a gain of at least $q(t+h-1)/2$.
A discarded clique containing $s\le h$ selected vertices loses at most $s(h-1)/2$ internal edges. Since the total number of removed vertices is $q$, summing over all discarded cliques gives a loss of at most $q(h-1)/2$.
Overall, the net gain \textit{within cliques} is thus at least $(q(t+h-1)-q(h-1))/2=qt/2$.

Any edge \textit{between different cliques} that is lost must have an endpoint among the $q$ removed vertices. Each removed vertex has at most $t/2$ neighbors outside its clique, so at most $qt/2$ such edges are lost. Newly added edges between cliques can only improve the count. 
Hence $e_H(S')\ge e_H(S)$.
\end{proof}

Thus an optimal $kt$-vertex set in $H$ can always be chosen as $k$ whole cliques, corresponding to a $k$-vertex set $S$ in $F$. Recall that since $F$ is regular, minimizing the cut cost of $S$ in $F$ corresponds to maximizing the number of edges induced by these cliques in $H$, up to the error introduced by rounding the numbers of matchings between cliques.
We now bound this rounding error to ensure that the YES-NO gap is preserved.

Let $S$ be any set of $k$ vertices in $F$, and write $C(S)=\bigcup_{u\in S}C_u$. The number of edges it induces in $H$ is exactly
\begin{equation}\label{eq:exact-count}
 e_H(C(S))=k\binom t2+t\sum_{\{u,v\}\subseteq S}a_{uv}.
\end{equation}
If there were no rounding in \eqref{eq:matching-count}, this would equal $k\binom t2+(t^2/(2r))e_F(S)$. Each floor operation decreases the count by less than $t$ edges, and there are at most $\binom k2$ pairs. Therefore
\begin{equation}\label{eq:round-error}
 0\le k\binom t2+\frac{t^2}{2r}e_F(S)-e_H(C(S))\le t\binom k2.
\end{equation}

We subtract the fixed contribution $k\binom{t}{2}$ of the edges within the selected cliques. Without rounding, the remaining edge count would equal $(t^2/(2r))e_F(S)$. We therefore multiply \eqref{eq:round-error} by $2r/t^2$ to obtain
\[
0\le e_F(S)-\frac{2r}{t^2}
\left(e_H(C(S))-k\binom t2\right)
\le\frac{2r}{t}\binom k2.
\]

We choose $t$ large enough that this error is at most $1/4$, for every $k\le N$. Since $rN\le2D$, we have
\[
\frac{2r}{t}\binom k2
\le\frac{rN^2}{t}
\le\frac{2DN}{t}.
\]
Therefore, it suffices to choose
\begin{equation}\label{eq:t-choice}
t=\lceil8DN\rceil.
\end{equation}
Since $D$ is constant, $t=O(N)$, so the construction remains polynomial in size.

Thus, for every $k$-vertex set $S$ in $F$,
\begin{equation}\label{eq:normalized-comparison}
e_F(S)-\frac14
\le
\frac{2r}{t^2}\left(e_H(C(S))-k\binom t2\right)
\le e_F(S).
\end{equation}
\subsection{Deriving the approximation hardness}

Suppose that there is a deterministic polynomial-time algorithm achieving approximation ratio $1-\delta$ for Densest $k$-Subgraph on all simple unweighted graphs, with $\delta$ as in Theorem~\ref{thm:main}.

We construct $H$ once and run the algorithm for every integer $k$ in the range $\tau N/2\le k\le N/2$, requesting a set of $kt$ vertices each time. There are at most $N$ calls. By Lemma~\ref{lem:cliques}, we can replace each output by the $k$ cliques containing the most selected vertices, without decreasing its edge count. Let $S$ be the $k$-vertex set in $F$ corresponding to these cliques.

Suppose the original instance is YES, and let $S_*$ be the set guaranteed by \eqref{eq:yes-in-F}, with $k=|S_*|$. Consider the algorithm's run for this value of $k$. By the approximation guarantee,
\[
e_H(C(S))\ge(1-\delta)e_H(C(S_*)).
\]

We now compare the internal edge weights of $S$ and $S_*$ in $F$, accounting for both the rounding error in constructing $H$ and the approximation error of the algorithm.

Recall that \eqref{eq:normalized-comparison} bounds the rounding error when translating an edge count in $H$ back to $F$. Applying it separately to $S_*$ and $S$, we get
\[
\begin{aligned}
e_F(S_*)&\le\frac{2r}{t^2}
\left(e_H(C(S_*))-k\binom t2\right)+\frac14,\\
e_F(S)&\ge\frac{2r}{t^2}
\left(e_H(C(S))-k\binom t2\right).
\end{aligned}
\]

Subtracting the second bound from the first, the identical contributions of the $k$ cliques cancel, giving
\[
e_F(S_*)-e_F(S)
\le\frac14+\frac{2r}{t^2}
\left(e_H(C(S_*))-e_H(C(S))\right).
\]

The remaining difference is controlled by the approximation guarantee above, which implies
\[
e_H(C(S_*))-e_H(C(S))
\le\delta e_H(C(S_*)).
\]
Therefore,
\[
e_F(S_*)-e_F(S)
\le\frac14+\delta\frac{2r}{t^2}e_H(C(S_*)).
\]

To bound the remaining term, recall that $C(S_*)$ contains all vertices of $k$ whole cliques in $H$. The edges induced by this vertex set are either within one of these cliques or between two different cliques. Using \eqref{eq:exact-count}, we have
\[
\begin{aligned}
\frac{2r}{t^2}e_H(C(S_*))
&=\frac{2r}{t^2}k\binom t2
+\frac{2r}{t}\sum_{\{u,v\}\subseteq S_*}a_{uv}\\
&\le rk+e_F(S_*),
\end{aligned}
\]
where the first term is at most $rk$, and the second is at most $e_F(S_*)$ because the matching counts were rounded down.

Since $F$ is $r$-regular, we have $2e_F(S_*)+\cut_F(S_*)=rk$, 
so $e_F(S_*)\le rk/2$. Thus,
\[
\frac{2r}{t^2}e_H(C(S_*))
\le rk+\frac{rk}{2}
=\frac{3rk}{2}
\le3D.
\]
The last inequality follows from $rk\le rN\le2D$. 

Combining the two error bounds gives
\[
e_F(S_*)-e_F(S)\le\frac14+3D\delta.
\]
The value $\delta=\tau/(192(L+4))=1/(12D)$ in Theorem~\ref{thm:main} gives
\[
\frac14+3D\delta=\frac12.
\]
Thus $e_F(S)\ge e_F(S_*)-1/2$. Applying \eqref{eq:regularity} to the two sets of the same size gives
\[
\begin{aligned}
\cut_F(S)
&=rk-2e_F(S)\\
&\le rk-2\left(e_F(S_*)-\frac12\right)\\
&=rk-2e_F(S_*)+1\\
&=\cut_F(S_*)+1\le2.
\end{aligned}
\]

We can now use the assumed approximation algorithm to distinguish the YES and NO cases of the original problem.

For each tested value of $k$, we take the $k$-vertex set $S$ in $F$ corresponding to the algorithm's output and compute its cut cost $\cut_F(S)$. We answer YES if at least one of these cuts has cost less than $3$, and NO otherwise.

This correctly decides the original problem: if the input is YES, we have shown that the run with $k=|S_*|$ produces a cut of cost at most $2<3$. If the input is NO, every set of every tested size has cut cost at least $4>3$, so the algorithm cannot find such a cut.

Since $H$ can be constructed in polynomial time and we make at most $N$ calls to the assumed polynomial-time approximation algorithm, this gives a polynomial-time algorithm for Problem~\ref{prob:cut-gap}. If Problem~\ref{prob:cut-gap} is NP-hard, it follows that $P=NP$.

\end{proof}

\subsection{A single-instance strengthening}
The reduction can also be modified to produce a single Densest $k$-Subgraph instance in which $k$ is exactly half the number of vertices.

We use the same construction of $F$, with two changes. First, increase $K$ to $\lceil64m/\tau\rceil$. Second, round each $n_i$ up to the smallest positive even integer satisfying $n_i\ge K(\mu_i+d_i/D)$. This ensures that every union of whole clouds has even size, allowing us to extend a YES cut using the pairs of padding vertices introduced below. The rounding adds fewer than $2m$ copies, so
\[
N-K\le\frac{2KL}{D}+2m\le\frac{\tau K}{4}.
\]
Thus the regularity of $F$ and the YES-NO cut bounds proved in the main proof remain valid, since their proofs use precisely this bound and $rn_i-d_i\ge D\mu_i$.

Now define
\[
q=2\left\lceil\frac{\tau N}{4}\right\rceil,
\qquad B=N-q.
\]
Here $B$ will be our fixed target size. Add $N/2-q$ disjoint pairs of new vertices, connecting the two vertices in each pair by an edge of weight $r$, with no other new edges. The resulting graph $G$ remains $r$-regular and has
\[
|V(G)|=N+2(N/2-q)=2B
\]
vertices.

In the YES case, let $S$ be the smaller side of the lifted YES cut in $F$. Since $n_i\ge K\mu_i$ and both sides of the original YES cut have weight at least $\tau$, each side of the lifted cut contains at least $\tau K$ vertices. Our choice of $K$ ensures $q\le\tau N/2+2\le\tau K$, so
\[
q\le|S|\le N/2\le B.
\]
Both $|S|$ and $B$ are even. We can therefore extend $S$ to exactly $B$ vertices by adding $(B-|S|)/2$ whole padding pairs. There are enough pairs because $|S|\ge q$, and adding whole pairs does not increase the cut cost, which remains at most $1$.

In the NO case, consider any $B$-vertex set $Q$ in $G$, and let $S=Q\cap V(F)$. Since there are only $N-2q$ padding vertices, we have
\[
q=B-(N-2q)\le|S|\le B=N-q.
\]
Thus both sides of the induced cut in $F$ contain at least $q\ge\tau N/2$ vertices. By the NO bound already established for $F$ in the main proof, $\cut_F(S)\ge4$. The padding edges have nonnegative weights, so $\cut_G(Q)\ge4$ as well.

Using the regularity of $G$, we obtain
\[
\text{YES:}\quad\OPT_B(G)\ge\frac{rB-1}{2},
\qquad
\text{NO:}\quad\OPT_B(G)\le\frac{rB-4}{2}.
\]

We can now apply the same clique-and-matching construction and approximation analysis from the main proof, but with the single target size $B$. The previous bounds apply because $G$ is $r$-regular, $B\le N$, and $rB\le2D$. Thus, with $t=\lceil8DN\rceil$, the rounding error is again at most $1/4$, and the approximation gap is preserved for $\delta=1/(12D)$.

The resulting simple unweighted graph $H'$ has $2Bt$ vertices, and its target size is
\[
k=Bt=\frac{|V(H')|}{2}.
\]
Hence the same approximation hardness holds even when $k$ is exactly half the number of vertices, via a polynomial-time many-one gap reduction. We use the multi-size reduction in the main proof for simplicity.

\subsection{Hardness on bounded-degree bipartite graphs}
\label{sec:degree13}

We now show that the hardness persists when the output graph is bipartite and every vertex has degree $12$ or $13$. We start from the regular weighted graph $G$ constructed in the preceding subsection, whose target size is half the number of vertices. We replace each vertex of $G$ by a regular bipartite graph, and use edges between these groups to represent the original edge weights.

The graphs within the groups will have enough edges crossing every internal cut that we can round a solution to whole groups. This will allow us to translate the cut gap in $G$ into an approximation gap in the new graph, as we did with the cliques.

\begin{theorem}\label{thm:degree13}
The reduction from Problem~\ref{prob:cut-gap} to Densest $k$-Subgraph also works for simple unweighted bipartite graphs $H$ satisfying
\[
\deg_H(v)\in\{12,13\}\quad\text{for every }v,
\qquad
k=\frac{|V(H)|}{2}.
\]
More precisely, for $\delta=1/(12D)$, there is a deterministic polynomial-time many-one gap reduction producing an integer threshold $\ell>0$ such that
\[
\text{YES:}\quad\OPT_k(H)\ge\ell,
\qquad
\text{NO:}\quad\OPT_k(H)<(1-\delta)\ell.
\]
\end{theorem}

Recall that the clique-rounding proof compares the internal edges gained by completing some groups with the external edges lost when vertices are removed from other groups. Here each vertex will have at most one external neighbor, so the internal gain must cover at most one lost edge per removed vertex. The next lemma supplies bipartite graphs with the cut bound needed for this comparison.

\begin{lemma}[Bipartite expanding groups]\label{lem:degree13-cores}
For every sufficiently large even integer $t$, one can construct in deterministic polynomial time a simple $12$-regular bipartite graph $R_t$ on $t$ vertices, with $t/2$ vertices in each part, such that
\begin{equation}\label{eq:degree13-expansion}
\cut_{R_t}(X)\ge2\min\{|X|,t-|X|\}
\qquad\text{for every }X\subseteq V(R_t).
\end{equation}
\end{lemma}

\begin{proof}
We first construct a regular graph with a bound on its adjacency eigenvalues. This bound will give a lower bound on the number of edges crossing any cut. By Alon's explicit-expander theorem~\cite[Theorem~1.3]{AlonExpanders}, for sufficiently large $t$ there is a deterministically constructible simple $12$-regular graph on $t/2$ vertices whose nontrivial adjacency eigenvalues have absolute value at most $2\sqrt{11}+1<8$.

To make the graph bipartite, take its bipartite double cover: replace each vertex $v$ by $v_L,v_R$ and each edge $uv$ by $u_Lv_R$ and $v_Lu_R$. The resulting graph $R_t$ is simple and $12$-regular, with all edges joining a left vertex to a right vertex. Its adjacency eigenvalues are those of the original graph together with their negatives. Thus its second-largest adjacency eigenvalue is at most $8$.

Let $A$ be the adjacency matrix of $R_t$. Its Laplacian is $12I-A$, so its second-smallest Laplacian eigenvalue is at least $12-8=4$. We use this bound to count the edges leaving a set $X$. The vector
\[
x=\mathbf{1}_X-(|X|/t)\mathbf{1}
\]
is orthogonal to the all-ones vector, and $x^{\mathsf T}(12I-A)x=\cut_{R_t}(X)$. The Rayleigh inequality therefore gives
\[
\cut_{R_t}(X)\ge4\|x\|_2^2
=4|X|\left(1-\frac{|X|}{t}\right)
\ge2\min\{|X|,t-|X|\}.
\]
\end{proof}

We now show that this cut bound allows us to round any solution to whole groups. As in the clique construction, we keep the groups containing the most selected vertices and complete them, while removing the selected vertices from the other groups.

\begin{lemma}[Rounding to whole groups]\label{lem:degree13-rounding}
Suppose a simple graph is partitioned into groups of $t$ vertices, each inducing a $d$-regular graph satisfying~\eqref{eq:degree13-expansion}, where $d$ is the same for all groups, and every vertex has at most one neighbor outside its group. For any set of $bt$ vertices, taking the union of the $b$ groups with the largest intersections with that set does not decrease the number of induced edges.
\end{lemma}

\begin{proof}
Let $T$ be a set of $bt$ vertices, and let $T'$ be the union of the $b$ groups containing the most vertices of $T$. Let $a$ be the number of vertices added to complete these groups. Since $|T|=|T'|=bt$, exactly $a$ selected vertices are removed from the remaining groups.

Write $C$ for the total number of edges crossing between selected and unselected vertices \emph{within} the groups. We first show that $C\ge2a$ by considering the sizes of the intersections with the retained groups.

If every retained group contains at least $t/2$ selected vertices, then its unselected vertices form the smaller side of its internal cut. By~\eqref{eq:degree13-expansion}, this cut has at least twice as many edges as there are unselected vertices. The retained groups have $a$ unselected vertices in total, so their internal cuts contribute at least $2a$ edges to $C$.

Otherwise, some retained group contains fewer than $t/2$ selected vertices. Since we retained the $b$ most occupied groups, every discarded group then contains at most $t/2$ selected vertices. Applying~\eqref{eq:degree13-expansion} gives at least twice as many crossing edges as selected vertices in each discarded group. There are $a$ selected vertices in the discarded groups, so these cuts again contribute at least $2a$ edges to $C$.

We now translate this cut bound into a gain in induced edges. Let $e_{\mathrm{in}}(T)$ count the edges induced by $T$ within the groups. Since every group is $d$-regular for the same $d$, counting degrees gives
\[
e_{\mathrm{in}}(T)=\frac{d|T|-C}{2}.
\]
The set $T'$ consists of whole groups, so it induces $d|T'|/2$ internal edges. Since $|T|=|T'|$, the internal gain is therefore
\[
e_{\mathrm{in}}(T')-e_{\mathrm{in}}(T)=\frac C2\ge a.
\]

Any edge between different groups that is lost must have an endpoint among the $a$ removed vertices. Each such vertex has at most one external neighbor, so at most $a$ external edges are lost. The internal gain covers this loss, giving $e_H(T')\ge e_H(T)$.

\end{proof}

\begin{proof}[Proof of Theorem~\ref{thm:degree13}]
We start from the $r$-regular weighted graph $G$ constructed in the preceding subsection. Recall that $G$ has exactly $2B$ vertices, with $B\le N$ and $rN\le2D$, and that
\[
\text{YES:}\quad\OPT_B(G)\ge\frac{rB-1}{2},
\qquad
\text{NO:}\quad\OPT_B(G)\le\frac{rB-4}{2}.
\]

Choose a sufficiently large even integer $t\ge8DN$, with $t=O(N)$. The lower bound will make the rounding error small, while choosing $t$ sufficiently large allows us to apply Lemma~\ref{lem:degree13-cores}. Both requirements can be met with $t=O(N)$, since $D$ and the minimum size required by that lemma are constants.

Replace each vertex $u$ of $G$ by a copy $Q_u$ of the graph $R_t$. Let $L_u$ and $R_u$ be the two parts of this group, each containing $t/2$ vertices. We now add edges between groups to represent the edge weights of $G$.

For every pair of distinct vertices $u,v$ of $G$, let $w_{uv}$ denote their edge weight and define
\[
a_{uv}=\left\lfloor\frac{t w_{uv}}{2r}\right\rfloor.
\]
Add $a_{uv}$ edges between $L_u$ and $R_v$, and another $a_{uv}$ edges between $L_v$ and $R_u$. We reserve each vertex as an endpoint of at most one external edge throughout the construction.

To see that there are enough vertices for these edges, consider either part of $Q_u$. It needs
\[
\sum_{v\ne u}a_{uv}
\le\frac{t}{2r}\sum_{v\ne u}w_{uv}
=\frac t2
\]
external endpoints, while the part contains $t/2$ vertices. Thus we can use distinct endpoints for all the edges, and every vertex has at most one neighbor outside its group.

Call the resulting graph $H$. All edges respect the global bipartition, and each vertex has $12$ internal neighbors and at most one external neighbor. Therefore $H$ is simple and bipartite, with
\[
\deg_H(v)\in\{12,13\}.
\]

We choose $k=Bt$. Since $G$ has $2B$ vertices, the graph $H$ has $2Bt$ vertices, so $k=|V(H)|/2$.

We next compare the induced edge counts in $H$ with those in $G$. By Lemma~\ref{lem:degree13-rounding}, an optimal $k$-vertex set in $H$ can be chosen as the union of $B$ whole groups. For a $B$-vertex set $U$ in $G$, write $Q(U)$ for the union of its corresponding groups in $H$.

Each whole group induces $12t/2=6t$ edges, and each pair of selected groups contributes $2a_{uv}$ external edges. Hence
\[
e_H(Q(U))=6Bt+2\sum_{\{u,v\}\subseteq U}a_{uv}.
\]

Without rounding the values $a_{uv}$ down to integers, the second term would equal $(t/r)e_G(U)$. We therefore multiply the edge count in $H$ by $r/t$ to compare it with the edge weight in $G$. Each floor operation loses fewer than two edges between a pair of selected groups, giving
\[
0\le6rB+e_G(U)-\frac rt e_H(Q(U))
\le\frac{2r}{t}\binom B2
\le\frac{rN^2}{t}
\le\frac{2DN}{t}
\le\frac14.
\]

The last two inequalities use $rN\le2D$ and $t\ge8DN$. Thus the normalized count differs from $6rB+e_G(U)$ by at most $1/4$.

Since $G$ is $r$-regular, every $B$-vertex set $U$ satisfies $e_G(U)=(rB-\cut_G(U))/2$. The normalized edge count before rounding is therefore $6rB+rB/2-\cut_G(U)/2$. The first two terms are the same for every such set; write their sum as $M=13rB/2$.

In the YES case, a cut of cost at most $1$ reduces this value by at most $1/2$, and rounding loses at most another $1/4$. In the NO case, every cut of this size has cost at least $4$, reducing the value by at least $2$. We obtain
\[
\text{YES:}\quad\frac rt\OPT_k(H)\ge M-\frac34,
\qquad
\text{NO:}\quad\frac rt\OPT_k(H)\le M-2.
\]

We now check that the approximation error is small enough to preserve this gap. Since $rB\le2D$, we have $M\le13D$. For the same constant $\delta=1/(12D)$ as in the main proof,
\[
\begin{aligned}
(1-\delta)\left(M-\frac34\right)-(M-2)
&=\frac54-\delta\left(M-\frac34\right)\\
&\ge\frac54-\frac{13}{12}
=\frac16>0.
\end{aligned}
\]

Thus even a $(1-\delta)$-fraction of the YES lower bound is strictly larger than the NO upper bound. To express this as a gap between integer edge counts, choose
\[
\ell=\left\lceil\frac tr\left(M-\frac34\right)\right\rceil
\]
Since $\OPT_k(H)$ is an integer, the YES lower bound gives $\OPT_k(H)\ge\ell$. Rounding the threshold up also preserves the strict NO bound, so $\OPT_k(H)<(1-\delta)\ell$ in the NO case. A $(1-\delta)$-approximation would therefore distinguish the two cases by comparing its output edge count with $(1-\delta)\ell$.

Finally, $N=O(m)$ and $t=O(N)$, so $H$ has $O(m^2)$ vertices. The expander construction and all remaining steps are deterministic and polynomial-time. Hence the reduction produces a single Densest $k$-Subgraph instance with the claimed properties.
\end{proof}

\subsection{Hardness for Densest At-Least-\texorpdfstring{$k$}{k}-Subgraph}
\label{sec:at-least-k}

We now extend the hardness result to Densest At-Least-$k$-Subgraph. In this problem, given a graph $J$ and an integer $\kappa$, the goal is to find a vertex set $T$ of size at least $\kappa$ maximizing $e_J(T)/|T|$. The size constraint allows us to select extra vertices, so we must account for their effect on the number of induced edges per vertex.

We add a disjoint regular graph and show that any feasible solution can be transformed into one containing all its vertices and exactly $k$ vertices from the original graph, while preserving or increasing the density. This will allow us to recover a solution to Densest $k$-Subgraph. This use of a disjoint graph is related to the dense-padding approach of Khuller and Saha~\cite{KS09}.

\begin{corollary}\label{cor:at-least-k}
Let $\varepsilon=\delta/10$, where $\delta$ is as in Theorem~\ref{thm:degree13}. A deterministic polynomial-time $(1-\varepsilon)$-approximation for Densest At-Least-$k$-Subgraph on simple unweighted bipartite graphs $J$ of maximum degree $52$ with $\kappa=3|V(J)|/4$ yields a deterministic polynomial-time algorithm for Problem~\ref{prob:cut-gap}.
\end{corollary}

\begin{proof}
We reduce from the bounded-degree bipartite Densest $k$-Subgraph instances constructed in Theorem~\ref{thm:degree13}. Let $H$ be such an instance, with $n$ vertices, maximum degree $13$, and target size $k=n/2$. Write $E_*=\OPT_k(H)$.

Each group in $H$ induces a $12$-regular graph. Selecting half of the groups gives a feasible set of $n/2=k$ vertices. Its internal edges alone number $12(n/2)/2=3n$, so
\[
E_*\ge 3n.
\]

Construct a disjoint $52$-regular bipartite graph $R$ on $n$ new vertices, using $52$ edge-disjoint perfect matchings between two equal parts. Our instances have even $n$ and sufficiently many vertices for these matchings. Set
\[
J=H\mathbin{\dot\cup}R,
\qquad
\kappa=n+k=\frac{3n}{2}.
\]
Since $|V(J)|=2n$, we have $\kappa=3|V(J)|/4$. The degree $52$ is chosen so that, after all of $R$ is selected, the density of the chosen set is at least $13$. This matches the maximum number of edges that can be lost by removing a vertex of $H$.

Let $T$ be any feasible set in $J$. We first add all missing vertices of $R$, and then remove vertices of $H$ until exactly $k$ remain. We show that each of these two steps preserves or increases the density.

Let $X=T\cap V(R)$ be the vertices of $R$ already selected. Since the maximum degree of $J$ is $52$, the density of $T$ is at most $26$. Regularity of $R$ gives
\[
e_R(V(R))-e_R(X)
=\frac{52(n-|X|)+\cut_R(X)}{2}
\ge26(n-|X|).
\]
Adding all missing vertices of $R$ therefore contributes at least $26$ edges per added vertex on average. This is at least the current density, so adding them preserves or increases the ratio of edges to vertices.

Once all of $R$ is selected, its $26n$ edges are induced, and the chosen set has at most $2n$ vertices. Its density is therefore at least
\[
\frac{|E(R)|}{2n}=\frac{26n}{2n}=13.
\]
Each selected vertex of $H$ has at most $13$ neighbors in the current set. Removing it loses at most $13$ edges, which is no greater than the current density. Thus each removal preserves or increases the density, and the density remains at least $13$ for the next removal.

Feasibility ensures that at least $k$ vertices of $H$ are selected: a set of at least $n+k$ vertices contains at least $k$ vertices outside $R$, since $R$ has only $n$ vertices. We can therefore remove vertices of $H$ until exactly $k$ remain, keeping all of $R$. The set has at least $n+k=\kappa$ vertices throughout this process.

We have shown that every feasible set can be transformed, while preserving or increasing its density, into all of $R$ together with a $k$-vertex set of $H$. The best such set induces $E_*$ edges in $H$. Conversely, this set is feasible in $J$, so the optimal density is exactly
\[
\max_{|T|\ge\kappa}\frac{e_J(T)}{|T|}
=\frac{26n+E_*}{n+k}.
\]

Suppose an algorithm achieves approximation ratio $1-\varepsilon$ for Densest At-Least-$k$-Subgraph. Apply it to $(J,\kappa)$ and transform its output as above. The resulting set contains all of $R$ and a $k$-vertex set $S$ in $H$, and its density satisfies
\[
\frac{26n+e_H(S)}{n+k}
\ge(1-\varepsilon)\frac{26n+E_*}{n+k}.
\]
Both densities have the same denominator $n+k$, and the edges in $R$ contribute the same $26n$ to their numerators. Multiplying by $n+k$ and subtracting $26n$ gives a lower bound on $e_H(S)$. To express the resulting error as a fraction of $E_*$, we use $E_*\ge3n$, which implies $26n+E_*\le10E_*$. Hence
\[
\begin{aligned}
e_H(S)
&\ge E_*-\varepsilon(26n+E_*)\\
&\ge(1-10\varepsilon)E_*,
\end{aligned}
\]

Taking $\varepsilon=\delta/10=1/(120D)$ gives $1-10\varepsilon=1-\delta$. The algorithm and transformation would therefore give a polynomial-time $(1-\delta)$-approximation for the Densest $k$-Subgraph instances of Theorem~\ref{thm:degree13}, and hence a polynomial-time algorithm for Problem~\ref{prob:cut-gap}.

Finally, $J$ is bipartite and has maximum degree $52$, and the construction is deterministic and polynomial-time.
\end{proof}

\subsection{Dependence on the OpenAI preprint}\label{sec:source}

If Problem~\ref{prob:cut-gap} is NP-hard for some fixed rational $L>0$, then Theorem~\ref{thm:degree13} and Corollary~\ref{cor:at-least-k} imply constant-factor NP-hardness of approximation for Densest $k$-Subgraph and Densest At-Least-$k$-Subgraph, respectively, under the stated graph and size restrictions. We use the cited intermediate results of OpenAI as hypotheses and do not independently verify their proofs here.

Assuming the correctness of the cited source statements, we prove that distinguishing the YES and NO cases in~\eqref{eq:starting-gap} is NP-hard by a polynomial-time reduction from 3SAT. The reduction uses intermediate results from OpenAI's \emph{Constant-factor hardness of uniform sparsest cut}~\cite{OpenAI}. We explain the guarantees provided by their construction and show that they imply exactly the YES and NO conditions of our starting problem. All references below refer to the pinned version in the bibliography.

\begin{proof}[Derivation of the Weighted Cut Gap promise]
Fix $T_0=10^{16}$. Given a 3CNF formula $\varphi$, the construction in Section~8.1 of OpenAI, based on Theorem~6.1 and Proposition~7.1, defines a graph with polynomially many vertices in the size of $\varphi$. Each vertex $i$ has a nonnegative weight $\mu_i^0$, with $\sum_i\mu_i^0=1$, and each edge $ij$ has a nonnegative weight $c_{ij}^0$. Write $\mu^0(U)=\sum_{i\in U}\mu_i^0$. The total edge weight is bounded by a fixed, known constant $W_0$ depending only on $T_0$.

The cited results establish the following two properties of this graph, depending on whether the original formula is satisfiable.

If $\varphi$ is satisfiable, there exist real numbers $b_i$, one for each vertex, such that
\[
\sum_{i<j}c_{ij}^0|b_i-b_j|\le5,
\]
and
\[
\mu^0(\{i:b_i>1/8\})\ge10^{-4},
\qquad
\mu^0(\{i:b_i<-1/8\})\ge10^{-4}.
\]
Here the bound $5$ follows from the bound $4$ in Theorem~6.1, with an additional error of at most $1$ from rounding the scores in Section~8.1. The two inequalities on vertex weights are also preserved by that rounding. We will use these properties to obtain a cheap cut with substantial weight on both sides.

If $\varphi$ is unsatisfiable, the source guarantees that every vertex set $U$ satisfies
\[
\cut_{c^0}(U)\ge T_0\mu^0(U)(1-\mu^0(U)).
\]
Indeed, coloring the vertices of $U$ by $1$ and the remaining vertices by $0$ gives a binary coloring whose variance under $\mu^0$ is $\mu^0(U)(1-\mu^0(U))$. The NO bound of Theorem~6.1, applied to the graph representation in Section~8.1, says that the weighted disagreement between colors is at least $T_0$ times this variance. That disagreement is precisely the cut cost. The inequality also holds when one side has zero weight, since all edge weights are nonnegative.

We now show that these two properties imply the Weighted Cut Gap promise.

Suppose first that $\varphi$ is satisfiable. Choose a threshold $\theta$ uniformly from $[-1/8,1/8]$ and define
\[
U_\theta=\{i:b_i>\theta\}.
\]
For every such threshold, both sides of the cut have weight at least $10^{-4}$, by the inequalities above.

An edge $ij$ crosses this cut only when $\theta$ lies between $b_i$ and $b_j$. Since the threshold interval has length $1/4$, this happens with probability at most $4|b_i-b_j|$. Therefore,
\[
\E_\theta[\cut_{c^0}(U_\theta)]
\le4\sum_{i<j}c_{ij}^0|b_i-b_j|
\le20.
\]
Hence there exists a cut with cost at most $20$ and vertex weight at least $10^{-4}$ on each side.

The graph weights defined so far may be irrational, whereas our starting problem requires rational weights. Lemma~8.1 of OpenAI allows us to compute nonnegative rational edge weights $\widetilde c_{ij}$ and vertex weights $\ell_i$ in polynomial time, with polynomial binary encoding lengths, satisfying
\[
\begin{gathered}
\widetilde c_{ij}\ge c_{ij}^0,
\qquad
\sum_{i<j}(\widetilde c_{ij}-c_{ij}^0)\le1,\\
0\le\ell_i\le\mu_i^0,
\qquad
\sum_i\ell_i\ge1-10^{-6}.
\end{gathered}
\]
Thus the cost of any cut increases by at most $1$, while the total discarded vertex weight is at most $10^{-6}$.

Since the retained vertex weights may sum to slightly less than $1$, normalize them by setting
\[
s=\sum_i\ell_i,
\qquad
\mu_i=\frac{\ell_i}{s}.
\]
We have $1-10^{-6}\le s\le1$. Consequently, for every vertex set $U$,
\[
\mu^0(U)-10^{-6}
\le\mu(U)
\le\frac{\mu^0(U)}{1-10^{-6}}
\le2\mu^0(U).
\]

In the satisfiable case, the cut found above therefore has cost at most $21$ under the rational edge weights, and both sides have normalized weight at least
\[
10^{-4}-10^{-6}>\tau=\frac1{20000}.
\]

In the unsatisfiable case, the rational edge weights only increase cut costs. Applying $\mu(U)\le2\mu^0(U)$ to both sides of the cut gives
\[
\mu(U)(1-\mu(U))
\le4\mu^0(U)(1-\mu^0(U)).
\]
Combining this with the original NO bound, we obtain, for every $U$,
\[
\cut_{\widetilde c}(U)
\ge T_0\mu^0(U)(1-\mu^0(U))
\ge\frac{10^{16}}4\mu(U)(1-\mu(U)).
\]

Finally, divide all edge weights by $22$, setting $c_{ij}=\widetilde c_{ij}/22$. In the satisfiable case, the cut has cost at most $21/22<1$, with both sides having weight at least $\tau$. In the unsatisfiable case, every cut satisfies
\[
\cut_c(U)
\ge\frac{10^{16}}{88}\mu(U)(1-\mu(U))
\ge\frac{64}{\tau}\mu(U)(1-\mu(U)).
\]
These are exactly the YES and NO conditions in~\eqref{eq:starting-gap}.

The total edge weight is at most $(W_0+1)/22$, so we may choose a fixed, known rational constant $L$ larger than this quantity. By the cited construction and Lemma~8.1, the resulting graph and its rational weights are computable in polynomial time.

We have therefore obtained a polynomial-time reduction from 3SAT to the Weighted Cut Gap problem, mapping satisfiable formulas to YES instances and unsatisfiable formulas to NO instances. Since 3SAT is NP-complete, distinguishing these two cases is NP-hard.
\end{proof}

\section*{Use of AI tools}

The author used generative AI tools to assist in developing and checking the mathematical arguments presented in this paper, as well as in preparing the manuscript. The author takes full responsibility for the contents of the paper.


\begin{thebibliography}{99}

\bibitem{BCCFV}
Aditya Bhaskara, Moses Charikar, Eden Chlamtac, Uriel Feige, and Aravindan Vijayaraghavan.
\emph{Detecting high log-densities: an $O(n^{1/4})$ approximation for densest $k$-subgraph}.
Proceedings of the 42nd ACM Symposium on Theory of Computing (STOC), pages 201-210, 2010.
\href{https://doi.org/10.1145/1806689.1806719}{doi:10.1145/1806689.1806719}; \href{https://arxiv.org/abs/1001.2891}{arXiv:1001.2891}.

\bibitem{LMT26}
Bundit Laekhanukit, Pasin Manurangsi, and Ohad Trabelsi.
\emph{A Note on Approximability of Densest At-Least-$k$-Subgraph}.
CoRR, abs/2605.25464, 2026.
\href{https://doi.org/10.48550/arXiv.2605.25464}{doi:10.48550/arXiv.2605.25464}; \href{https://arxiv.org/abs/2605.25464}{arXiv:2605.25464}.

\bibitem{Feige}
Uriel Feige.
\emph{Relations between average case complexity and approximation complexity}.
Proceedings of the 34th Annual ACM Symposium on Theory of Computing (STOC), pages 534-543, 2002.
\href{https://doi.org/10.1145/509907.509985}{doi:10.1145/509907.509985}.

\bibitem{Khot}
Subhash Khot.
\emph{Ruling Out PTAS for Graph Min-Bisection, Dense $k$-Subgraph, and Bipartite Clique}.
SIAM Journal on Computing, 36(4):1025-1071, 2006.
\href{https://doi.org/10.1137/S0097539705447037}{doi:10.1137/S0097539705447037}.

\bibitem{Manurangsi}
Pasin Manurangsi.
\emph{Almost-polynomial ratio ETH-hardness of approximating densest $k$-subgraph}.
Proceedings of the 49th Annual ACM SIGACT Symposium on Theory of Computing (STOC), pages 954-961, 2017.
\href{https://doi.org/10.1145/3055399.3055412}{doi:10.1145/3055399.3055412}; \href{https://arxiv.org/abs/1611.05991v2}{arXiv:1611.05991v2}.

\bibitem{OpenAI}
OpenAI.
\emph{Constant-factor hardness of uniform sparsest cut}.
Preprint, September 24, 2026.
\href{https://github.com/openai/math/blob/adc7f1241b42e322a6451854ab7e4b4c146bf78a/preprints/Constant-factor-hardness-of-uniform-sparsest-cut-September-24-2026/Constant-factor-hardness-of-uniform-sparsest-cut-September-24-2026.pdf}{Pinned manuscript}
and \href{https://github.com/openai/math/tree/adc7f1241b42e322a6451854ab7e4b4c146bf78a/preprints/Constant-factor-hardness-of-uniform-sparsest-cut-September-24-2026/build/source}{LaTeX source}.
\par Repository commit: \texttt{adc7f1241b42e322a6451854ab7e4b4c146bf78a}.


\bibitem{AlonExpanders}
Noga Alon.
\emph{Explicit Expanders of Every Degree and Size}.
Combinatorica 41 (2021), 447--463.
\href{https://doi.org/10.1007/s00493-020-4429-x}{doi:10.1007/s00493-020-4429-x}.

\bibitem{KS09}
Samir Khuller and Barna Saha.
\emph{On Finding Dense Subgraphs}.
Proceedings of ICALP 2009, LNCS 5555, pages 597--608.
\href{https://doi.org/10.1007/978-3-642-02927-1_50}{doi:10.1007/978-3-642-02927-1\_50}.

\bibitem{Czupor}
\'Abel Czupor.
\emph{Constant-factor NP-hardness for Densest $k$-Subgraph}.
Revision 2, November 28, 2026.
\href{https://doi.org/10.5281/zenodo.24627778}{doi:10.5281/zenodo.24627778}.

\bibitem{Bonnet}
\'Edouard Bonnet.
\emph{Constant-Factor Hardness of Treewidth and Related Parameters}.
Preprint, 2026.
\href{https://arxiv.org/abs/2612.04558}{arXiv:2612.04558}.

\end{thebibliography}
\end{document}